\documentclass[a4paper,11pt]{article}
\usepackage{amssymb}
\usepackage{amsmath}
\usepackage{xspace}
\usepackage{caption}
\usepackage{appendix}
\usepackage{float}
\usepackage{hyperref}
\usepackage{diagbox}
\usepackage{soul}
\usepackage{subfig}
\usepackage{slashed}
\usepackage{amsfonts}
\usepackage{multirow}
\usepackage{mathrsfs}
\usepackage{graphicx}
\usepackage{amsmath}
\usepackage{amssymb}
\usepackage{bm}
\usepackage{bbm}
\usepackage{color}
\usepackage{tcolorbox,colortbl}
\usepackage{booktabs}
\usepackage{comment}
\usepackage{slashed}
\usepackage{geometry}
\usepackage{authblk}
\usepackage[numbers,sort&compress]{natbib}

\newcommand{\als}{\alpha_s}
\newcommand{\gev}{~\rm GeV}

\newcommand{\revise}[1]{{\color{red}#1}}
\allowdisplaybreaks[4]
\newcommand{\mb}{\overline{m_b}}
\newcommand{\beq}{\begin{equation}}
\newcommand{\eeq}{\end{equation}}
\newcommand{\bqa}{\begin{eqnarray}}
\newcommand{\eqa}{\end{eqnarray}}

\newcommand{\bseq}{\begin{subequations}}
\newcommand{\eseq}{\end{subequations}}

\title{Mixed QCD and electroweak corrections to Higgs boson decay to massive bottom quarks}

\author[1]{Wen-Long Sang}
\author[2,3]{Jian Wang}
\author[4,5]{Yefan Wang}

\affil[1]{\it School of Physical Science and Technology, Southwest University, Chongqing 400700, China}
\affil[2]{\it School of Physics, Shandong University, Jinan, Shandong 250100, China}
\affil[3]{\it Center for High Energy Physics, Peking University, Beijing 100871, China}
\affil[4]{\it Department of Physics and Institute of Theoretical Physics, Nanjing Normal University, Nanjing, Jiangsu 210023, China}
\affil[5]{\it Nanjing Key Laboratory of Particle Physics and Astrophysics, Nanjing Normal University, Nanjing,
Jiangsu 210023, China}

\date{\today}

\begin{document}

\maketitle

\begin{abstract}
We present a calculation of the mixed QCD and electroweak corrections to the Higgs boson decay into massive
bottom quarks, including the previously neglected $H\to b\bar{b}Z$
contribution. The decay width is obtained from the Higgs self-energy
using the optical theorem. After integration-by-parts reduction, the
master integrals are evaluated through differential equations and a
systematic expansion in the small bottom-quark mass. Numerical results
are provided in both the on-shell and $\overline{\mathrm{MS}}$ mass
schemes, together with the $\alpha(0)$, $\alpha(M_Z)$, and $G_\mu$
electroweak input schemes. The $b\bar{b}Z$ contribution amounts to
about $0.5\%$ of the total width and is therefore indispensable for
sub-percent precision, while its mixed QCD--electroweak counterpart is
numerically insignificant at present. Higher-order corrections
substantially reduce the electroweak input scheme dependence.

\end{abstract}

\newpage
\section{Introduction}
The dominant decay mode of the Standard Model (SM) Higgs boson, $H \to b\bar{b}$, serves as the primary probe of the bottom-quark Yukawa coupling $y_b = \sqrt{2}\,m_b/v$ and as the principal anchor for the determination of the total Higgs width.
Any deviation of the measured $H \to b\bar{b}$ rate from the SM prediction would directly signal physics beyond the SM.
The current LHC experiments constrain the bottom-quark Yukawa coupling modifier $\kappa_b = y_b/y_b^{\rm SM}$ at the $10\%$–$20\%$ level \cite{ATLAS:2024fkg}.
The High-Luminosity LHC (HL-LHC) will improve the bound to $2.5\%$–$4.2\%$ \cite{ATLAS:2018jlh}. 
Future $e^+e^-$ Higgs factories — FCC-ee, CEPC, and ILC — project sub-percent precision: the FCC-ee anticipates $0.21\%$ on $\sigma \times {\cal B}(H \to b\bar{b})$ and $0.38\%$–$0.49\%$ on $\kappa_b$ \cite{Altmann:2025feg}, while the CEPC targets $0.14\%$ on the signal strength \cite{Zhu:2022lzv,CEPCPhysicsStudyGroup:2022uwl}.
The unprecedented experimental precision makes the theoretical prediction the limiting factor in extracting the bottom-quark Yukawa coupling.

The next-to-leading order (NLO)
 QCD  corrections to the Higgs boson decay into massive bottom quarks have been computed in Refs. \cite{Braaten:1980yq,Sakai:1980fa,Janot:1989jf,Drees:1990dq}.
 The next-to-next-to-leading order (NNLO) QCD corrections were calculated both numerically \cite{Bernreuther:2018ynm,Behring:2019oci,Somogyi:2020mmk} and analytically \cite{Wang:2023xud,Chetyrkin:1995pd,Harlander:1997xa,Primo:2018zby}.
Even higher-order QCD corrections have been obtained for the bottom-quark-Yukawa-coupling induced decay \cite{Gorishnii:1990zu,Chetyrkin:1996sr,Baikov:2005rw,Anastasiou:2011qx,DelDuca:2015zqa,Herzog:2017dtz,Mondini:2019gid,Chen:2023fba,Fox:2025cuz}, indicating good convergence of the perturbative series.
The top-quark Yukawa coupling could induce a contribution to the decay $H\to b\bar{b}$ from NNLO \cite{Kniehl:1994vq,Chetyrkin:1995pd,Larin:1995sq,Primo:2018zby}, with the next-to-NNLO (N$^3$LO) \cite{Mondini:2020uyy,Wang:2024ilc} and  next-to-next-to-NNLO (N$^4$LO) \cite{Wang:2026zfy,Chen:2026gls} results also available.
These contributions dominate the higher-order corrections owing to the presence of large logarithms $\ln^n(m_H^2/m_b^2)$.
Note that there is no such logarithmic enhancement in the decay into all hadronic states \cite{Chetyrkin:1997vj,Davies:2017xsp}.
The parton shower effects \cite{Bizon:2019tfo,Hu:2021rkt} and higher-order QCD corrections to the $H \to bbj $ \cite{Mondini:2019vub} and $H\to b\bar{b}b\bar{b}$ \cite{Gao:2019ypl} processes have also been investigated.
 
In contrast, the study of electroweak (EW) corrections remains limited.
The NLO EW corrections to the Higgs boson decay into massive bottom quarks were computed long ago \cite{Dabelstein:1991ky,Kniehl:1991ze}.
The mixed QCD--EW corrections, which have been considered in \cite{Kataev:1997cq,Mihaila:2015lwa},
reduce the decay width by  $0.3\%$.
 However, the massive loop diagram with a virtual $Z$ boson is evaluated using an expansion of $m_H^2/M_Z^2$, which is greater than one in the physical region, combined with Padé approximations \cite{Mihaila:2015lwa}. 
 Although this method has been verified for the EW correction, its validity in the mixed QCD--EW correction needs to be tested.
 Moreover, the contribution from $H\to b\bar{b}+Z$ is neglected in \cite{Mihaila:2015lwa} due to the argument that the phase space is strongly suppressed and that it is possible to experimentally distinguish this final state from $H\to b\bar{b}$.
 However, when the $Z$ boson decays into neutrinos, this final state is difficult to distinguish experimentally from $H\to b\bar{b}$, and its contribution should therefore be included in the inclusive $H\to b\bar{b}$ decay width.
 The phase space suppression could be compensated by the large $HZZ$ coupling with respect to the bottom-quark Yukawa coupling.
 In this paper, we present a full calculation of the mixed QCD--EW correction, which takes the $H\to b\bar{b}Z$ contribution into account.

This paper is organized as follows.
In section \ref{sec:frame}, we describe the framework to perform the calculation,
including the computational techniques and renormalization.
We present the numerical results of the decay width in section \ref{sec:num}.
We conclude in section \ref{sec:con}.
In appendix \ref{sec:app}, we collect the results in the  modified minimal subtraction ($\overline{\rm MS}$) scheme.

\section{Calculation framework}
\label{sec:frame}

\begin{figure}[hbtp]
\centering
\includegraphics[width=0.9\textwidth]{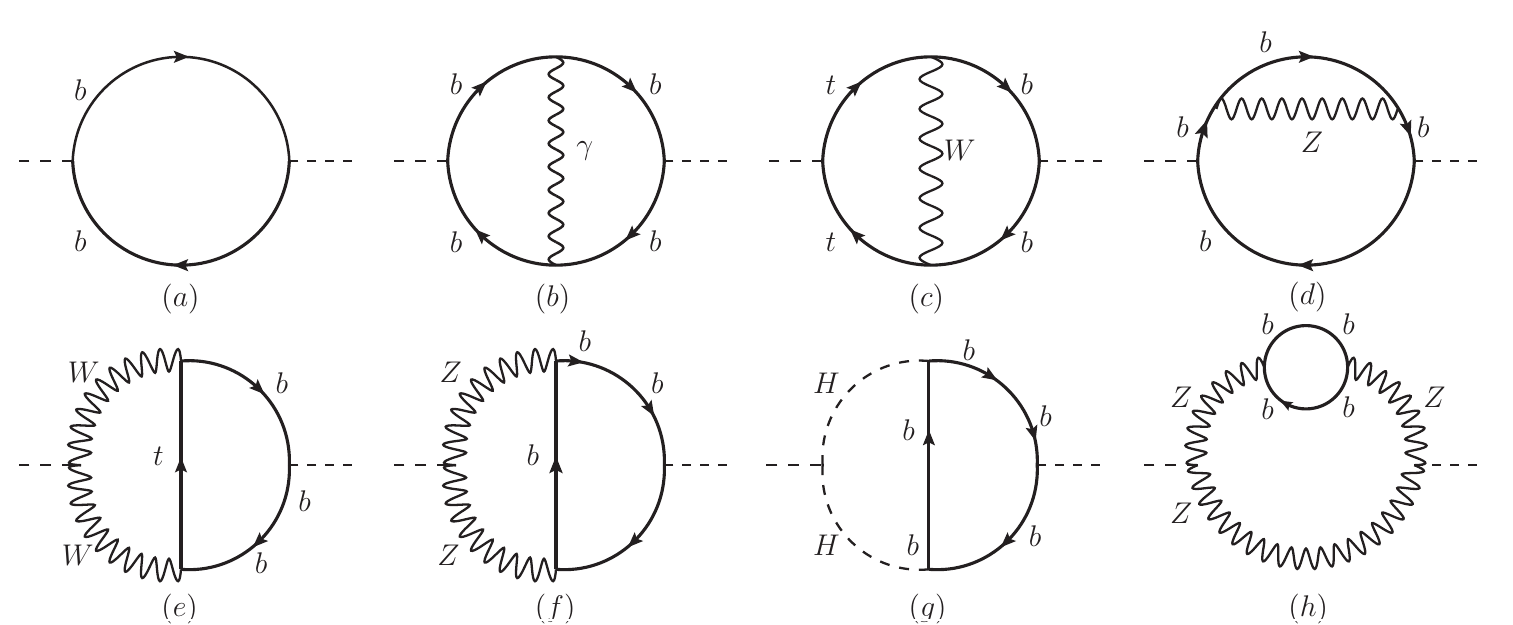}
\caption{Representative Feynman diagrams contributing to $H\to b\bar{b}$ at LO and NLO.}
\label{Feynman:Diagram:LO:NLO}
\end{figure}

\begin{figure}[hbtp]
\centering
\includegraphics[width=0.9\textwidth]{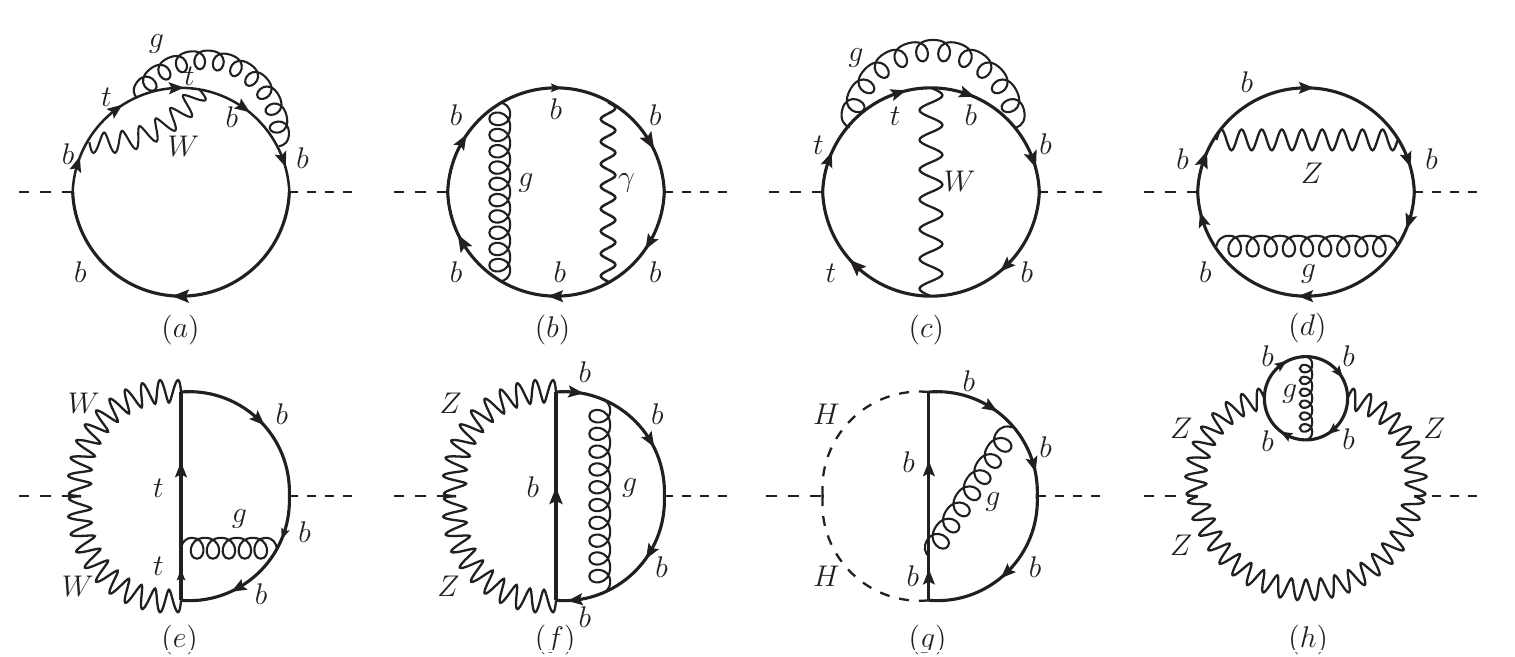}
\caption{Representative Feynman diagrams contributing to $H\to b\bar{b}$ at NNLO.}
\label{Feynman:Diagram:NNLO}
\end{figure}

To calculate the decay rate $\Gamma(H \to b\bar{b})$,
we use the optical theorem which for our application has the form
\beq
\Gamma(H \to b\bar{b}) = \frac{1}{m_H} \operatorname{Im}_{b\bar{b}} \left[ \mathcal{A}_H(q^2 = m_H^2 + i0^+) \right],
\eeq
where $\mathcal{A}_H(q^2)$ denotes the Higgs boson self-energy amplitude with an external momentum $q$. 
The notation ${\rm Im}_{b\bar{b}}$ indicates that the cut must pass through one bottom quark pair \footnote{Other propagators could also be cut. For example, the cut on a $Z$ propagator in addition to the $b\bar{b}$ pair would contribute to $H\to b\bar{b}+Z $. } in order to obtain the imaginary part.
The Feynman diagrams and corresponding amplitudes are generated using {\tt FeynArts}~\cite{Hahn:2000kx}. 
There are 1, 70, and 586 diagrams at the one-loop, two-loop, and three-loop levels, respectively, where all tadpole diagrams are included. 
Representative leading order (LO) and NLO diagrams are shown in Fig.~\ref{Feynman:Diagram:LO:NLO}, while representative NNLO QCD and mixed QCD--EW corrections are depicted in Fig.~\ref{Feynman:Diagram:NNLO}.

The amplitudes are manipulated using the packages {\tt FeynCalc}~\cite{Mertig:1990an} and {\tt FormLink}~\cite{Feng:2012tk}. 
Because the Higgs boson is a scalar, the amplitudes can be written as a linear combination of scalar integrals after simplifying the Lorentz algebra and Dirac traces.
These integrals are then reduced to master integrals (MIs) via integration-by-parts (IBP) identities using {\tt Kira}~\cite{Klappert:2020nbg} and {\tt Blade}~\cite{Guan:2024byi}. We obtain one family with two MIs at one loop, seven families with 49 MIs at two loops, and thirty families with 569 MIs at three loops.
In this procedure, we have employed {\tt CalcLoop}~\cite{calcloop} to classify Feynman integrals into distinct families. 
 Note that we do not have to impose cuts at this stage, since all the above manipulations commute with taking the cuts.
We work in the Feynman gauge and regulate ultraviolet (UV) and infrared (IR) divergences via dimensional regularisation in $d=4-2\epsilon$ dimensions. 

The master integrals required for the EW corrections generally involve three or four mass scales, i.e., \(\{m_H,m_b,M_Z\}\) or   $\{m_H,m_b,M_W, m_t\}$.
 We do not pursue full analytical results, but express the results in a series of $r=m_b^2/m_X^2$ where $m_X$ denotes one of the other mass scales.
 Due to the large mass hierarchy between $m_b$ and the other scales, this series converges rapidly.  Following the strategy in Refs.~\cite{Li:2025mng,Chen:2025qgy,Li:2025pbt,Liu:2026ray,Li:2026zsu}, we perform the expansion in $r$.
The asymptotic expansions of the MIs around $r=0$ are obtained by solving their corresponding differential equations (DEs) with respect to $r$.
The complete set of MIs within a given family is denoted by $\vec{J}$.
It satisfies the DEs 
\begin{equation}\label{eq-de}
    \frac{\partial}{\partial r}\vec{J}\;=\;{\bf M}(r,\epsilon)\vec{J},
\end{equation}
where ${\bf M}(r,\epsilon)$ is a matrix in the Fuchsian form at $r=0$, i.e., it has at most simple poles at this point. 
This ensures that the solution admits an expansion of the following form
\begin{equation}\label{eq-asy}
    \vec{J}(r,\epsilon) = \sum_{\alpha\in \Omega} r^\alpha \sum_{k=0}^{k_\alpha}\sum_{n=0}^{\infty} \vec{a}_{\alpha,k,n}(\epsilon)\,r^{n}\ln^k r,
\end{equation}
where $\Omega$ is a finite set of  characteristic exponents determined by the DEs, and $k_\alpha$ is a non-negative integer indicating the maximal power of $\ln r$ associated with the exponent $\alpha$. Substituting Eq.~\eqref{eq-asy} into Eq.~\eqref{eq-de}, we determine the exponents $\alpha$ and $k_{\alpha}$ by matching the leading singular terms, and obtain the coefficients $\vec{a}_{\alpha,k,n}$ through recurrence relations supplemented by appropriate initial conditions. 
In our calculation, the initial conditions are evaluated using the package {\tt AMFlow}~\cite{Liu:2017jxz,Liu:2022chg,Liu:2022mfb,Liu:2020kpc}. In both the construction of the differential equations and the determination of the initial conditions, cuts are imposed on the relevant propagators.

The sum of all loop diagrams is automatically free of IR divergences, but still contains UV divergences.
The UV divergences induced by virtual gluons can be canceled by the renormalization of the strong coupling and quark masses, which are performed in the $\overline{\rm MS}$ and on-shell (OS) schemes, respectively.
The UV divergences induced by electroweak bosons cancel after performing the renormalization of the particle masses and the QED coupling in the OS scheme~\cite{Ross:1973fp,Hollik:1988ii}.
Specifically, we adopt the {\it Fleischer-Jegerlehner tadpole prescription}~\cite{Fleischer:1980ub,Dittmaier:2022maf,Denner:2019vbn}, i.e.,
we include all tadpole diagrams consistently in both the bare amplitudes and the self-energies that are used to evaluate the renormalization constants.


We consider three commonly used variants of the electroweak OS scheme: the $\alpha(0)$, the $\alpha(M_Z)$, and the $G_\mu$ scheme, 
which differ from each other in handling the QED coupling renormalization.
In the $\alpha(0)$ scheme, the QED coupling is defined by the precisely measured fine structure constant in the Thomson limit, with the corresponding charge renormalization 
constant $\delta Z_e$
\beq\label{eq:ze:orig}
\delta Z_e|_{\alpha(0)}= {1\over 2} \Pi^{AA}(0)-{s_W\over c_W}
{\Sigma^{A Z}_T(0) \over M_Z^2},
\eeq
where ${\Pi^{AA}(s)}\equiv \Sigma_T^{AA}(s)/s$ denotes the photon vacuum polarization. 
Since ${\Pi^{AA}(s)}$ is inevitably contaminated by non-perturbative hadronic contributions at low invariant mass, 
it is convenient to rewrite $\delta{Z_e}$ as
\bqa
\delta{Z_e}\big|_{\alpha(0)} &=& {1\over 2} \Delta{\alpha_{\rm had}^{(5)}}(M_Z)
+{1\over 2}{\rm Re}\, \Pi^{{AA}(5)}(M_Z^2)
+  {1\over 2}\Pi^{AA}_{\rm rem}(0)-{s_W\over c_W}
{\Sigma^{A Z}_T(0)\over M_Z^2}.
\label{dZe:alpha(0):scheme}
\eqa
Here $\Delta{\alpha_{\rm had}^{(5)}}(M_Z)$, which can be extracted from the $R$-ratio measurement,  encompasses all low-energy hadronic contributions. 
$\Pi^{{AA}(5)}(M_Z^2)$ represents the photon vacuum polarization induced by the five massless quarks at the scale $M_Z^2$. 
$\Pi^{AA}_{\rm rem}(0)$  denotes the remaining contribution to the vacuum polarization 
from the $W$ boson, charged leptons, and the top quark, which can be computed perturbatively.

The charge renormalization constant in the $\alpha(M_Z)$ and $G_\mu$ schemes
can be readily converted from the counterpart in the $\alpha(0)$ scheme: 
\bseq
\bqa
&& \delta{Z_e}\big|_{\alpha(M_Z)}=\delta{Z_e}\big|_{\alpha(0)}- {1\over 2} \Delta\alpha(M_Z),
\\
&& \delta Z_e|_{G_\mu}=\delta Z_e|_{\alpha(0)}-{1\over 2}\Delta r,
\label{Delta:alpha:split:into:two:terms}
\eqa
\eseq
where the $\mathcal{O}(\alpha)$ expressions of $\Delta\alpha(M_Z)$ and $\Delta r$ 
can be found in Ref.~\cite{Denner:1991kt}. 
The effective QED couplings in $\alpha(M_Z)$ and $G_\mu$ schemes are defined by
\begin{subequations}
\bqa
\label{dZe:alpha(MZ):scheme}
&& \alpha\left(M_Z\right)=\frac{\alpha(0)}{1-\Delta \alpha\left(M_Z\right)},
\\
\label{dZe:Gmu:scheme}
&& \alpha_{G_\mu}=\frac{\sqrt{2}}{\pi}G_{\mu} M_W^2\left(1-\frac{M_W^2}{M_Z^2}\right),
\eqa
\end{subequations}
where large (non-)logarithmic corrections from light fermion and top quark loops 
are resummed,  so that perturbative convergence behavior is improved.
For further details, we refer readers to Refs.~\cite{Denner:1991kt,Sun:2016bel,Chen:2018xau,Sang:2025jfl}.


To calculate the mixed QCD--EW corrections to $H\to b\bar{b}$, we need the electric charge, field and mass renormalization constants, {\it e.g.}, $\delta Z_e$, $\delta Z_H$, $\delta M_Z$, $\delta M_W$, and $\delta m_b$, up to the 
$\mathcal{O}(\alpha\alpha_s)$ accuracy.  
Various counterterms can be read off directly
from the analytic $\mathcal{O}(\alpha\alpha_s)$ gauge-boson and Higgs self-energies given in Refs.~\cite{Djouadi:1993ss,Kniehl:1994ph,Borrill:1994nk}.  
To ensure consistent treatment of tadpole contributions and systematic  asymptotic expansion in terms of $m_b/m_H$, we follow the procedure of Ref.~\cite{Denner:1991kt} and rederive these renormalization 
constants to $\mathcal{O}(\alpha\alpha_s)$ accuracy.





\section{Numerical results}
\label{sec:num}
For numerical calculations,  the particle masses are taken to be 
\begin{align}
    m_H & = 125.09~ {\rm GeV}, \quad M_W= 80.3692 ~{\rm GeV},\quad M_Z= 91.1879~{\rm GeV}, \nonumber \\
     m_t & = 172.69~{\rm GeV}, \quad m_b = 5.07~{\rm GeV},\nonumber \\
    m_e & = 0.51099895\times 10^{-3} ~{\rm GeV}, \quad m_{\mu} = 0.10565837~{\rm GeV}, \quad m_{\tau}  = 1.77686~{\rm GeV}
\end{align}
and the running bottom-quark mass is $\overline{m_b}(\overline{m_b})=4.18$ GeV.
The electroweak coupling is given by
\begin{align}
     \alpha(0)=\frac{1}{137.035999},\quad
     \alpha(M_Z)=\frac{1}{128.932},\quad
     \alpha_{G_{\mu}} = \frac{1}{132.168}\,
\end{align}
in three different schemes.
The strong coupling is chosen to be $\alpha_s(M_Z) = 0.1180\pm 0.0009$.

We first present the results in terms of the OS bottom-quark mass. 
The LO decay width is given by
\begin{align}
 \Gamma_{\rm LO} &=  \Gamma_0 \times\left(1-9.86\times 10^{-3}\left(\frac{m_b}{5.07~{\rm GeV}}\right)^2+1.62\times 10^{-5}\left(\frac{m_b}{5.07~{\rm GeV}}\right)^4+\mathcal{O}(m_b^6)\right)
\end{align}
where \(\Gamma_0= 3\alpha m_H m_b^2  /(8\sin^2\theta_W M_W^2)\) with $\sin^2\theta=1-M_W^2/M_Z^2$.
In the $\alpha(M_Z)$ and $G_{\mu}$ schemes, 
 the electromagnetic coupling $\alpha(0)$  in $\Gamma_0$ is replaced by $\alpha(M_Z)$ or $\alpha_{G_{\mu}}$.
We have expanded the result up to $\mathcal{O}(m_b^4)$, which exhibits a good convergence.
The NLO EW correction is given by
\begin{align}
    \Gamma_{\rm EW} &= c_0 \Delta{\alpha_{\rm had}^{(5)}}(M_Z)\Gamma_{\rm LO}+ \Gamma_0 \frac{\alpha}{\pi}\bigg\{ c_1 +\frac{1}{3} L_m +(c_2+0.0002L_m)\left(\frac{m_b}{5.07{~\rm GeV}}\right)^2\\&
    +\lambda_Z\bigg[ 0.8530\left(\frac{5.07~{\rm GeV}}{m_b}\right)^2- 0.2108+ (0.0398-0.0094L_m) \left(\frac{m_b}{5.07{~\rm GeV}}\right)^2 \bigg]
    +\mathcal{O}(m_b^4)\bigg\}, \nonumber
\end{align}
where we have used $\Delta{\alpha_{\rm had}^{(5)}}=0.02764$ and $L_m = \log(m_b/(1~{\rm GeV}))$.
The numerical coefficients in different schemes are shown in Tab. \ref{tab:nloew}.

\begin{table}[htbp]
  \centering
  \begin{tabular}{lccc}
    \toprule
    Schemes & $c_0$ & $c_1$ & $c_2$ \\
    \midrule
    $\alpha(0)$     & 1 & $-3.9003$ & $0.0531$ \\
    $\alpha(M_Z)$   & 0 & $-17.4274$ & $0.1865$ \\
    $G_\mu$         & 0 & $-4.9498$  & $0.0635$ \\
    \bottomrule
  \end{tabular}
  \caption{Numerical values of the coefficients in the NLO EW correction.}
  \label{tab:nloew}
\end{table}

We introduce a parameter \(\lambda_Z\)  to keep track of the contribution from the \(H\to b\bar b Z\) channel, which first appears at NLO in the electroweak coupling.
The first term in the bracket arise from the $HZZ$ coupling,
while the other terms come from the $Hb\bar{b}$ coupling.
This contribution contains a $Z$ boson in the final state, and therefore is suppressed by the phase space integration, compared to $H\to b\bar{b}(+\gamma)$.
However, the $HZZ$ coupling is greater than the bottom-quark Yukawa coupling.
As a result, this contribution is not negligible.

We have computed the corresponding QCD corrections using the same calculation framework.
The NLO QCD correction is given by
\begin{align}
   \Gamma_{\rm QCD_{NLO}} =\Gamma_0 \frac{\alpha_s}{\pi}\left[-16.3161+4L_m+(0.3676-0.0789L_m )\left(\frac{m_b}{5.07{~\rm GeV}}\right)^2+\mathcal{O}(m_b^4)\right],
   \label{eq:qcdnlo}
\end{align}
which agrees with the result in Ref.~\cite{Harlander:1997xa}.
The NNLO QCD correction reads
\begin{align}
    \Gamma_{\rm QCD_{NNLO}}&=\Gamma_0 \left(\frac{\alpha_s}{\pi}\right)^2\bigg\{ (7L_m-28.5532)L_{\mu}+0.7922L_m^2 -38.5495L_m+114.8818\nonumber\\&
     +[ (0.6434  - 0.1380 L_m) L_{\mu}\nonumber\\&  -8.1636 + 3.4106 L_m - 0.4802 L_m^2 + 0.0423 L_m^3 - 
 0.0022 L_m^4 ] \left(\frac{m_b}{5.07{~\rm GeV}}\right)^2\nonumber\\& + \mathcal{O}(m_b^4) \bigg\}
\end{align}
with $L_{\mu}=\log\frac{\mu_R^2}{1~{\rm GeV}^2}$.
It is easy to check that the $\mu_R$ dependent term cancels the scale dependence of $\alpha_s$ in Eq. (\ref{eq:qcdnlo}).

The mixed QCD--EW correction is given by
\begin{align}
    \Gamma_{\rm QCD\times EW} &= d_0 \Delta{\alpha_{\rm had}^{(5)}}(M_Z)\Gamma_{\rm QCD_{NLO}}+ \Gamma_0 \frac{\alpha_s\alpha}{\pi^2}\bigg\{d_1 +d_2 L_m + \frac{4}{3} L_m^2 \nonumber\\&
    +(d_3 +d_4 L_m - 0.0284 L_m^2)\left(\frac{m_b}{5.07{~\rm GeV}}\right)^2  \nonumber\\& +\lambda_Z\bigg[0.8530\left(\frac{5.07~{\rm GeV}}{m_b}\right)^2+
    (2.4593 - 0.8432L_m ) \nonumber\\&
    + (-0.5891 + 0.3108 L_m - 0.0378 L_m^2)\left(\frac{m_b}{5.07{~\rm GeV}}\right)^2 \bigg]
    +\mathcal{O}(m_b^4)\bigg\},
\end{align}
where the numerical coefficients in different schemes are shown in Tab. \ref{tab:ewqcd}.

\begin{table}[htbp]
  \centering
  \begin{tabular}{lccccc}
    \toprule
 Schemes & $d_0$ & $d_1$ & $d_2$ & $d_3$ & $d_4$ \\
    \midrule
    $\alpha(0)$   & 1 & $97.4663$  & $-20.9289$ & $-3.1955$ & $0.7107$ \\
    $\alpha(M_Z)$ & 0 & $318.1758$ & $-75.0372$ & $-8.1685$ & $1.7773$ \\
    $G_\mu$       & 0 & $70.3701$ & $-25.1270$ & $-3.1455$ & $0.7934$ \\
    \bottomrule
  \end{tabular}
    \caption{Numerical values of the coefficients in the mixed QCD--EW correction.}
  \label{tab:ewqcd}
\end{table}

\begin{table}[H]
	\centering
	\scalebox{0.9}{
		\begin{tabular}{clcccccc}
			\toprule
            $\Gamma_{H\to b\bar{b}}$&
			$\alpha$-scheme &
			LO  &
			${\rm QCD}_{\rm NLO}$ & ${\rm QCD}_{\rm NNLO}$ &
			${\rm EW}_{\rm NLO}$ & ${\rm QCD}\times {\rm EW}$ & ${\rm Sum}$ \\
			\midrule
            \multirow{4}{*}{OS}&
			$\alpha(0)$ &
            6.0430&
			-2.0884&
			-0.8659&
            0.1202+ $0.0094{\lambda_Z}$&
            -0.0249+ $0.0009{\lambda_Z}$&
            3.1944
            \\
			\cmidrule{2-8}
   		&$\alpha(M_Z)$&
             6.4228&
			-2.2197&
			-0.9203&
            -0.2674+ $0.0107{\lambda_Z}$&
            0.1112+ $0.0010{\lambda_Z}$&
            3.1384
            \\
			\cmidrule{2-8}
      	&$G_{\mu}$&
             6.2656&
			-2.1653&
			-0.8977&
            -0.0662+ $0.0102{\lambda_Z}$&
            0.0170+ $0.0010{\lambda_Z}$&
            3.1644
            \\
			\midrule
\multirow{4}{*}{$\overline{\rm MS}$} &
           $\alpha(0)$&
            1.8079 &
           0.3656 &
            0.0900 &
            0.0390 + $0.0112{\lambda_Z} $ &
            0.0129 + $0.0001{\lambda_Z} $ &
           2.3268 \\ 
   		\cmidrule{2-8}
            &$\alpha(M_Z)$&
             1.9216 &
             0.3886 &
             0.0957 &
            -0.0766 + $0.0127{\lambda_Z} $ &
            -0.0098 + $0.0002{\lambda_Z} $ &
             2.3322 \\ 
            \cmidrule{2-8} 
           &$G_{\mu}$&
             1.8745 &
             0.3791 &
             0.0933 &
            -0.0165 + $ 0.0121 \lambda_Z$ &
            -0.0051 + $0.0001{\lambda_Z} $ &
            2.3375 \\  
			\midrule   
		\end{tabular}}
	\caption{The decay width (in units of MeV) calculated in different schemes and at different perturbative orders, with $m_b=5.07$ GeV, $\overline{m_b}(m_H)=2.7635$ GeV, $\alpha_s(m_H)=0.1122$, and $\mu_R=m_H$. The decay width in the $\overline{\rm MS}$ scheme is obtained using the OS to $\overline{\rm MS}$ mass conversion relation, in which the tadpole contributions are neglected. } 
	\label{tab:width}
\end{table}

The above results can be transformed in terms of the $\overline{\rm MS}$  bottom-quark mass. 
We provide the explicit form in appendix \ref{sec:app}.
In Tab.~\ref{tab:width}, we summarize the decay width of $H\to b\bar{b}$, decomposed into the LO contribution, the
NLO and NNLO QCD corrections, the NLO EW correction, and the
mixed QCD--EW correction, for different combinations of the
renormalization schemes for the bottom-quark mass and the electromagnetic
coupling.

At LO the decay width exhibits a pronounced dependence on the input scheme of
the electromagnetic coupling: in the OS mass scheme the LO width
ranges from $6.043$~MeV in the $\alpha(0)$ scheme to $6.423$~MeV in the
$\alpha(M_Z)$ scheme, corresponding to a $6\%$ variation, with the $G_\mu$
scheme lying in between. Since the QCD corrections in the OS scheme are
dominated by terms proportional to the LO width, they inherit a similar scheme
dependence, reducing the LO decay width by about $35\%$ at NLO and by a further
$14\%$ at NNLO. The situation changes once the NLO EW correction is included:
it amounts to $+0.13$~MeV in the $\alpha(0)$ scheme but $-0.26$~MeV in the
$\alpha(M_Z)$ scheme, and thus compensates the LO scheme dependence to a large
extent. As a consequence, the total width including all available corrections
varies only between $3.138$~MeV and $3.194$~MeV, corresponding to a residual
$\alpha$-scheme uncertainty of about $1.8\%$ in the OS scheme.

The pattern of the perturbative expansion is qualitatively different in the
$\overline{\mathrm{MS}}$ mass scheme. Owing to the smallness of the running
bottom-quark mass evaluated at $\mu_R=m_H$, the LO width is reduced to
$1.808$--$1.922$~MeV, and the QCD corrections turn positive, enhancing the LO
result by roughly $20\%$ at NLO and $5\%$ at NNLO. After the NLO EW and the
mixed QCD--EW corrections are taken into account, the total width
stabilizes at about $2.33$~MeV, with a scheme variation of only $0.5\%$ among
the $\alpha(0)$, $\alpha(M_Z)$, and $G_\mu$ schemes, to be compared with the
$1.8\%$ uncertainty in the OS scheme. This demonstrates the improved
perturbative stability of the $\overline{\mathrm{MS}}$ formulation.
The mixed QCD--EW correction  in the $G_\mu$ scheme at $\lambda_Z=0$ amounts to $-0.3\%$ of the corresponding LO result, 
which agrees with the calculation in Ref.~\cite{Mihaila:2015lwa}.

It is worth emphasizing the importance of the $b\bar{b}Z$  contributions. Although
small in absolute size, being of order $0.01$~MeV in the
$\overline{\mathrm{MS}}$ scheme, they constitute a non-negligible fraction of
the NLO EW correction itself. In the $G_\mu$ scheme, for instance, this
kind of contribution shifts the EW correction from $-0.017$~MeV to
$-0.004$~MeV, and is thus larger than the net EW correction; in the
$\alpha(0)$ scheme it accounts for about one quarter of the total EW
correction. 
The corresponding terms in the mixed QCD--EW
correction are at the level of $10^{-4}$--$10^{-3}$~MeV and are numerically
insignificant at the current accuracy. 
Since the $b\bar{b}Z$ contributions account for approximately $0.5\%$ of the total width, which is comparable to the residual
electroweak input scheme uncertainty in the $\overline{\mathrm{MS}}$ scheme, they must
be retained in any theoretical prediction aiming at sub-percent precision.

Fig.~3 shows the renormalization-scale dependence of the decay width in
the $\overline{\mathrm{MS}}$ bottom-quark mass scheme and the
$\alpha(M_Z)$ coupling scheme, with $\mu_R$ varied from $m_H/4$ to
$2m_H$. 
The strong coupling is evolved in the six-flavor scheme,
and the bottom-quark mass is chosen to have the same running behaviour as the bottom-quark Yukawa coupling \cite{Bednyakov:2016onn}.
We use the {\tt mr} package \cite{Kniehl:2016enc} to perform the evolutions, where both QCD and EW effects are included.
The LO prediction decreases rapidly with increasing $\mu_R$,
whereas the inclusion of the NLO QCD and EW corrections substantially
reduces this variation. The prediction through NNLO QCD, including the
NLO EW and mixed QCD--EW contributions, is nearly flat around
$\mu_R=m_H$, demonstrating the improved
perturbative stability of the $\overline{\mathrm{MS}}$ prediction.

For comparison, we also show the scale dependence after including higher-order QCD corrections, the
$\mathrm{N}^3\mathrm{LO}$ \cite{Wang:2024ilc} and partial $\mathrm{N}^4\mathrm{LO}$ \cite{Wang:2026zfy} corrections.
We find that the corresponding curves
remain stable over the entire scale interval and lie close to each
other, exhibiting a mild increase toward larger scales. 
The strong coupling and the bottom-quark mass entering these corrections are evolved in the five-flavor scheme with only QCD running effects, since the $\mathrm{N}^3\mathrm{LO}$ and partial $\mathrm{N}^4\mathrm{LO}$ corrections are obtained using the effective Lagrangian with the top quark integrated out.

Lastly, we provide the $H\to b\bar{b}$ decay width that combines the partial N$^4$LO QCD prediction \cite{Wang:2026zfy}
 and the mixed QCD--EW correction, 
 \begin{align}
      \Gamma_{H\rightarrow b\bar{b}}^{\overline{\rm MS}}
     & = 2.367 ^{+0.024}_{-0.032}({\rm scl.})^{+0.005}_{-0.005}({\alpha_s})  ^{+0.004}_{-0.008}(\alpha){~\rm MeV}\,.
 \end{align}
The scale uncertainty is evaluated by varying the renormalization scale around its default value $m_H$ by a factor of two.
The second error is induced by $\delta \alpha_s = 0.0009$,
while the last error denotes the $\alpha$ scheme uncertainty with the central value given in the $\alpha(M_Z)$ scheme.
\begin{figure}
    \centering
    \includegraphics[width=0.8\linewidth]{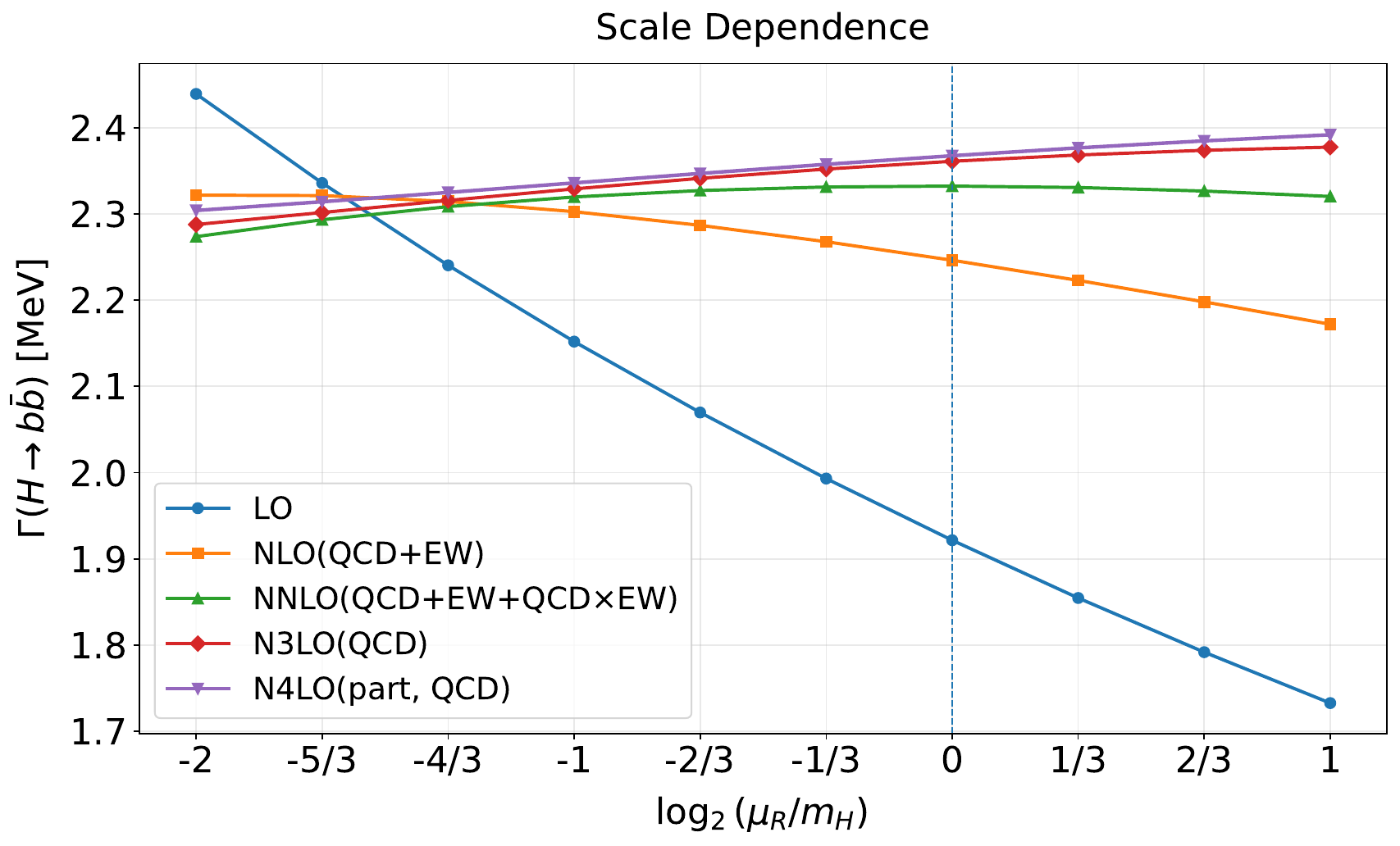}
    \caption{Scale dependence of the decay width at different perturbative orders in the $\overline{\rm MS}$ bottom-quark mass and the $\alpha(M_Z)$ coupling scheme.
    }
    \label{fig:Scale}
\end{figure}

\section{Conclusion}
\label{sec:con}


We have calculated the mixed QCD and electroweak corrections to
$\Gamma(H\to b\bar{b})$ with massive bottom quarks, consistently
including real $Z$-boson emission through the $H\to b\bar{b}Z$ channel.
The calculation combines the optical theorem, integration-by-parts
reduction, and differential equations for the master integrals, whose
solutions are obtained as rapidly convergent expansions in the small
bottom-quark mass. Results have been presented for different
bottom-quark mass and electroweak input schemes.

The $b\bar{b}Z$ terms contribute approximately $0.01\,\mathrm{MeV}$ at
NLO in the electroweak coupling, corresponding to about $0.5\%$ of the
total width. They constitute a sizable fraction of the net electroweak
correction and must be retained in theoretical predictions aiming at
sub-percent accuracy. In contrast, the corresponding mixed
QCD--EW terms are only of order
$10^{-4}$--$10^{-3}\,\mathrm{MeV}$ and are numerically negligible at
the current level of precision. Including the higher-order corrections
reduces the residual electroweak-scheme variation to approximately
$0.5\%$ in the $\overline{\mathrm{MS}}$ scheme, compared with about
$1.8\%$ in the OS scheme.

Combining the partial $\mathrm{N}^4\mathrm{LO}$ QCD result with the
electroweak and mixed QCD--EW corrections, we obtain
a prediction that improves the perturbative stability and theoretical
control of the dominant Higgs decay channel, and that provides a precise
basis for extracting the bottom-quark Yukawa coupling at current and
future collider experiments.

\section*{Acknowledgements}
We would like to thank Long-Bin Chen for collaboration at the early stage of this work.
We thank Hong-Yang Han for helpful discussions. 
The work of W.-L. S. is supported by the National Natural Science Foundation of China (NNSFC) under Grant No.~12375079.
The work of J. W. was supported by the NNSFC under No. 12375076  and No. 12321005.
The work of Y. W. was supported by the NNSFC under No. 12405117.
J. W. also acknowledges the Mainz Institute for Theoretical
Physics (MITP) of the Cluster of Excellence PRISMA+ (Project ID
390831469) for its hospitality and support.

~

{\it Note added:} 
While we were finalizing this manuscript, Ref. \cite{Chen:2026qgn} appeared, reporting a calculation of the mixed QCD--EW corrections in the on-shell scheme, excluding the \(b\bar b Z\) contribution. We find agreement with their result for the corresponding contribution.

\appendix
\section{Results in the  $\overline{\rm MS}$ scheme}
\label{sec:app}

The relation between the on-shell and $\overline{\rm MS}$ mass of the bottom quark through $\mathcal{O}(\alpha\alpha_s)$ is given by
\begin{align}
m_b &= \overline m_b \left[
1+\frac{\alpha_s}{\pi}A_{\rm QCD1}
+\frac{\alpha}{\pi}A_{\rm EW}
+\frac{\alpha\alpha_s}{\pi^2}A_{\rm mix}
+\frac{\alpha_s^2}{\pi^2}A_{\rm QCD2}
\right],\\[2pt]
A_{\rm QCD1} &= \overline L_{\mu m}+\frac{4}{3},\\[2pt]
A_{\rm EW} &=
1.4253\,\overline L_{\mu m}
+2.6839\,\overline L_m-13.1261 \notag\\
&\quad+\left(\frac{\overline m_b}{4.18 \gev}\right)^2
\left(-0.0011\,\overline L_{\mu m}
-0.0030\,\overline L_m+0.0145\right)\notag\\
&\quad+\left(-26.8203\,\overline L_{\mu m}
-53.6407\,\overline L_m+251.7736\right)_{\rm tadpole},
\\[2pt]
A_{\rm mix} &=
-0.5139\,\overline L_{\mu m}^{\,2}
+24.3170\,\overline L_{\mu m}
-7.7567\,\overline L_m^{\,2}\notag\\
&\quad-5.0728\,\overline L_{\mu m}\overline L_m
+75.2752\,\overline L_m-183.1791\notag\\
&\quad+\left(\frac{\overline m_b}{4.18\gev}\right)^2
\big(-0.0023\,\overline L_{\mu m}^{\,2}
+0.0404\,\overline L_{\mu m}
-0.0035\,\overline L_m^{\,2}\notag\\
&\qquad
-0.0091\,\overline L_{\mu m}\overline L_m
+0.0262\,\overline L_m-0.0536\big)\notag\\
&\quad+\left(
32.3122\,\overline L_{\mu m}^{\,2}
-830.5649\,\overline L_{\mu m}
+236.5300\,\overline L_m^{\,2}\right.\notag\\
&\qquad\left.
+182.8893\,\overline L_{\mu m}\overline L_m
-2164.6770\,\overline L_m+4870.9729
\right)_{\rm tadpole},
\\[2pt]
A_{\rm QCD2} &=
\frac{11}{8}\,\overline L_{\mu m}^{\,2}
+5.04167\,\overline L_{\mu m}
+\frac{1}{3}\,\overline L_m^{\,2}-4.15655\,\overline L_m+22.05045\notag\\
&\quad
+\left(\frac{\overline m_b}{4.18\gev}\right)^2
\left(0.00005\,\overline L_m-0.00032\right),
\end{align}
where  $\bar{L}_m = \log\left(\overline{m_b}/(1~{\rm GeV})\right)$,  $\bar{L}_{\mu m} = \log\left(\mu_R^2/\overline{m_b}^2\right)$, and the subscript ``tadpole" indicates the contributions from tadpole diagrams.
The above expressions are obtained with the input parameters mentioned above. 
We present below the decay width of $H\to b\bar{b}$ in the $\overline{\rm MS}$ scheme. We adopt the same definition of the $\overline{\rm MS}$ bottom-quark mass as that in Ref.~\cite{Mihaila:2015lwa}, where tadpole contributions are neglected. 
The LO result is given by
\begin{align}
 \bar{\Gamma}_{\rm LO} &=  \bar{\Gamma}_0 \times\left(1-6.70\times 10^{-3}\left(\frac{\mb}{4.18~{\rm GeV}}\right)^2+7.48\times 10^{-6}\left(\frac{\overline{m_b}}{4.18~{\rm GeV}}\right)^4+\mathcal{O}(\mb^6)\right)
\end{align}
with $\bar{\Gamma}_0=( 3\alpha m_H \mb^2  )/(8\sin^2\theta_W M_W^2)$.
The NLO EW correction in the $\overline{\rm MS}$ scheme is given by
\begin{align}
    \bar{\Gamma}_{\rm EW} &= c_0 \Delta{\alpha_{\rm had}^{(5)}}(M_Z)\bar{\Gamma}_{\rm LO}+ \bar{\Gamma}_0 \frac{\alpha}{\pi}\bigg\{ c_1  +5.7012 \bar{L}_m+2.8506\bar{L}_{\mu m} \nonumber\\
    &+(c_2-0.0779\bar{L}_m-0.0405\bar{L}_{\mu m})\left(\frac{\mb}{4.18{~\rm GeV}}\right)^2 \\&
    +\lambda_Z\bigg[ 1.2549\left(\frac{4.18~{\rm GeV}}{\mb}\right)^2- 0.2108+ (0.0270-0.0064\bar{L}_m) \left(\frac{\mb}{4.18{~\rm GeV}}\right)^2 \bigg]
    +\mathcal{O}(\overline{m_b}^4)\bigg\},\nonumber
\end{align}
with the coefficients given below.
\begin{table}[htbp]
  \centering
  \begin{tabular}{lccc}
    \toprule
    Schemes & $c_0$ & $c_1$ & $c_2$ \\
    \midrule
    $\alpha(0)$   & 1 & $-30.1525$ & $0.4169$ \\
    $\alpha(M_Z)$ & 0 & $-43.6796$ & $0.5075$ \\
    $G_\mu$       & 0 & $-31.2021$ & $0.4239$ \\
    \bottomrule
  \end{tabular}
\end{table}

We also present the NLO QCD corrections
\begin{align}
   \bar{\Gamma}_{\rm QCD_{NLO}} &=\overline{\Gamma}_0 \frac{\alpha_s}{\pi}\bigg[-13.6495+4\bar{L}_m
   +2\bar{L}_{\mu m} \nonumber\\
   &+(0.2142-0.0536\bar{L}_m-0.0268 \bar{L}_{\mu m})\left(\frac{\overline{m_b}}{4.18{~\rm GeV}}\right)^2+\mathcal{O}(\overline{m_b}^4)\bigg],
   \label{eq:qcdnloinMS}
\end{align}
and NNLO QCD corrections
\begin{align}
    \bar{\Gamma}_{\rm QCD_{NNLO}}&=\overline{\Gamma}_0 \left(\frac{\alpha_s}{\pi}\right)^2\bigg\{ \frac{15}{4}\bar{L}_{\mu m}^2+15\bar{L}_m\bar{L}_{\mu m}+15.4588 \bar{L}_m^2-44.4355\bar{L}_{\mu m}-93.3024\bar{L}_m\nonumber\\
    &+122.5841
     +(-0.0015\bar{L}_m^4+0.0288\bar{L}_m^3-0.0770\bar{L}_{\mu m}^2-0.3082\bar{L}_{m}\bar{L}_{\mu m}-0.5229\bar{L}_{m}^2\nonumber\\
     &+1.1410\bar{L}_{\mu m} 
     +3.0186\bar{L}_{m}-4.9508) \left(\frac{\overline{m_b}}{4.18{~\rm GeV}}\right)^2 + \mathcal{O}(\overline{m_b}^4) \bigg\}.
\end{align}
Note that the above logarithms at leading power in the bracket in NLO corrections appear since we have adopted the $\overline{\rm MS}$ mass in the Yukawa coupling.
This result agrees with the calculation in Ref.~\cite{Chetyrkin:1995pd}.

The mixed QCD--EW correction is given by 
\begin{align}
    \bar{\Gamma}_{\rm QCD\times EW} &= d_0 \Delta{\alpha_{\rm had}^{(5)}}(M_Z)\bar{\Gamma}_{\rm QCD_{NLO}}+ \bar{\Gamma}_0 \frac{\alpha_s\alpha}{\pi^2}\bigg\{d_1 +d_2 \bar{L}_m +d_3  \bar{L}_{\mu m}+ 7.2913  \bar{L}_m^2  \nonumber\\&
    +7.2913  \bar{L}_m \bar{L}_{\mu m} +1.8228 \bar{L}_{\mu m}^2  \nonumber\\
&    +(d_4 +d_5 \bar{L}_m +d_6 \bar{L}_{\mu m}-0.4183 \bar{L}_m^2 -0.4183\bar{L}_m \bar{L}_{\mu m}  -0.1076\bar{L}_{\mu m}^2 )\left(\frac{\overline{m_b}}{4.18{~\rm GeV}}\right)^2  \nonumber\\& +\lambda_Z\bigg[1.2549\left(\frac{4.18~{\rm GeV}}{\overline{m_b}}\right)^2+
    (1.8972 - 0.8432\bar{L}_m-0.4216\bar{L}_{\mu m} ) \nonumber\\&
    + (-0.2649 + 0.1770 \bar{L}_m - 0.0257 \bar{L}_m^2+0.1017 \bar{L}_{\mu m} -0.0257\bar{L}_m\bar{L}_{\mu m} )\left(\frac{\overline{m_b}}{4.18{~\rm GeV}}\right)^2 \bigg]\nonumber\\
&    +\mathcal{O}(\mb^4)\bigg\},
\end{align}
where the numerical coefficients in different schemes can be found below.
\begin{table}[htbp]
  \centering
  \small
  \setlength{\tabcolsep}{4pt}
  \begin{tabular}{lccccccc}
    \toprule
 Schemes & $d_0$ & $d_1$ & $d_2$ & $d_3$ & $d_4$ & $d_5$ & $d_6$ \\
    \midrule
    $\alpha(0)$   & 1 & $61.9790$ & $-44.1881$ & $-22.0940$ & $-8.5639$ & $3.7791$ & $1.8831$ \\
    $\alpha(M_Z)$ & 0 & $246.6163$ & $-98.2964$ & $-49.1482$ & $-11.4609$ & $4.5041$ & $2.2456$ \\
    $G_\mu$       & 0 & $32.0841$ & $-48.3862$  & $-24.1931$ & $-8.4923$ & $3.8354$ & $1.9112$ \\
    \bottomrule
  \end{tabular}
\end{table}

\bibliographystyle{JHEP}
\bibliography{reference}
\end{document}